\documentclass[superscriptaddress,
aps,
prl,
twocolumn,
showpacs,
nofootinbib,
longbibliography,
notitlepage,
floatfix]{revtex4-2}

\usepackage{mathtools}
\usepackage{amsbsy}
\usepackage{amstext}
\usepackage{amsmath}
\usepackage{amssymb}
\usepackage{txfonts}
\usepackage{color}
\usepackage{graphicx}
\usepackage{wrapfig}
\usepackage{float}
\usepackage[normalem]{ulem}
\usepackage{physics}
\usepackage{bbold}
\usepackage{cancel}

\usepackage[version=4]{mhchem} 
\usepackage{xcolor} 
\usepackage{multirow} 
\usepackage[caption=false]{subfig}

\usepackage[unicode=true,pdfusetitle,
 bookmarks=false,
 breaklinks=false,
 pdfborder={0 0 1},
 backref=false,
 colorlinks=true, linkcolor=magenta, urlcolor=gray, citecolor=olive, filecolor=blue]
 {hyperref}

\hypersetup{
 bookmarksnumbered=false,
 bookmarksopen=false}

\makeatletter

\@ifundefined{textcolor}{}{
 \definecolor{BLACK}{gray}{0}
 \definecolor{WHITE}{gray}{1}
 \definecolor{RED}{rgb}{1,0,0}
 \definecolor{GREEN}{rgb}{0,0.7,0}
 \definecolor{BLUE}{rgb}{0,0,1}
 \definecolor{CYAN}{cmyk}{1,0,0,0}
 \definecolor{MAGENTA}{cmyk}{0,1,0,0}
 \definecolor{YELLOW}{cmyk}{0,0,1,0}
}

\newcommand{\beq}{\begin{equation}}
\newcommand{\eeq}{\end{equation}}
\newcommand{\beqa}{\begin{eqnarray}}
\newcommand{\eeqa}{\end{eqnarray}}

\let\origaddcontentsline\addcontentsline
\newcommand{\suppressTOC}{\let\addcontentsline\@gobblethree}
\newcommand{\restoreTOC}{\let\addcontentsline\origaddcontentsline}

\makeatother
\begin{document}

\title{From a $\pi$ jump to a metrologically useful finite-width transition in the lock-in phase of color centers}

\author{Ainitze Biteri-Uribarren}
\affiliation{Department of Physical Chemistry, University of the Basque Country UPV/EHU, Apartado 644, 48080 Bilbao, Spain}
\affiliation{EHU Quantum Center, University of the Basque Country UPV/EHU, Bilbao, Spain}

\author{Pablo Acedo}
\affiliation{EHU Quantum Center, University of the Basque Country UPV/EHU, Bilbao, Spain}
\affiliation{Department of Physics, University of the Basque Country UPV/EHU, Apartado 644, 48080 Bilbao, Spain}
\affiliation{IKERBASQUE, Basque Foundation for Science, 48011 Bilbao, Spain}

\author{Oliver T. Whaites}
\affiliation{Department of Physical Chemistry, University of the Basque Country UPV/EHU, Apartado 644, 48080 Bilbao, Spain}
\affiliation{EHU Quantum Center, University of the Basque Country UPV/EHU, Bilbao, Spain}

\author{Jorge Casanova}
\affiliation{Department of Physical Chemistry, University of the Basque Country UPV/EHU, Apartado 644, 48080 Bilbao, Spain}
\affiliation{EHU Quantum Center, University of the Basque Country UPV/EHU, Bilbao, Spain}


\begin{abstract}
Microwave-free, all-optical schemes of color centers offer a noninvasive and scalable route to quantum sensing, relying on photoluminescence (PL) features that appear at specific magnetic fields under continuous laser pumping. Here, we study the lock-in detection of these features, focusing on the phase of the first harmonic of the PL when color centers are driven by a slow control field. In the idealized limit of instantaneous spin relaxation, this phase jumps abruptly by $\pi$ when crossing the center of a PL dip. In real color centers, however, relaxation to the steady state takes a finite time, depends on the magnetic field, and proceeds through several decay channels. We show that these generic features turn the $\pi$ jump into a smooth transition that encodes the magnetic field, making the phase a useful observable for magnetometry that is robust to multiplicative noise. We develop an analytical description of this transition, predicting its center and width and identifying the mechanisms that set them. To support the calculations, we carry out simulations of phase detection near the excited-state level anticrossing of the NV center and find good agreement with the analytical predictions. We estimate a sensitivity of about 10~$\mu$T/$\sqrt{\text{Hz}}$ for each NV center in an ensemble at a collection efficiency of 10\%.
\end{abstract}

\maketitle

\textit{Introduction.--} Optically active spin defects in solids, such as nitrogen-vacancy (NV) centers in diamond \cite{doherty2013}, silicon vacancies in silicon carbide \cite{Tarasenko2018}, and boron vacancies in hexagonal boron nitride \cite{roberts2025}, offer a powerful platform for quantum sensing \cite{degen2017} of magnetic \cite{barry2020} and electric fields \cite{dolde2011,block2021}, as well as temperature \cite{fujiwara2021}. Their success stems from a spin state that can be initialized and read out optically, and coherently controlled with microwave (MW) driving. However, MW driving is undesirable or impractical in many applications, such as those sensitive to heating \cite{wang2022,herman2024} or to the MW field itself \cite{maksymov2013,dhungel2026}, or requiring galvanic isolation \cite{hildago2026}. Moreover, MW delivery adds to hardware complexity and scales poorly, as it becomes increasingly difficult to drive large ensembles uniformly.

These limitations have motivated the development of MW-free, All-Optical (AO) sensing schemes \cite{Wickenbrock2016}. Here, a physical quantity is inferred directly from the photoluminescence (PL) under laser excitation, which exhibits characteristic features at particular values of an applied magnetic field. Such features are attributed to level anticrossings (LACs) \cite{ivady2021} between the spin states of the defect, as well as cross relaxation with other spins in the lattice, both optically dark and active \cite{rodzon2025, zheng2025}. As these features occur at degeneracies between spin levels, any quantity that shifts these levels, such as magnetic field \cite{Wickenbrock2016,dhungel2024,sengottuvel2025,epsinos2026,dhungel2026} and temperature \cite{anisimov2016,rodzon2025}, can be converted into a measurable change in the PL.

In practice, AO schemes often make use of on lock-in detection, where an oscillating magnetic field imprints its modulation on the signal, moving it away from low-frequency technical noise. For small modulation amplitudes, the demodulated signal varies linearly with the magnetic field near the center of the dip, and this linear response is what AO sensing commonly exploits. Typically, either its magnitude or its in-phase component is used \cite{Wickenbrock2016,anisimov2016,zheng2025,dhungel2026}, such that the phase is discarded or treated as a fixed reference to be calibrated. The phase, however, reflects the finite rate at which the spin populations respond to the modulation, and thus carries information on the underlying spin dynamics. While it has been documented experimentally in a few cases \cite{zheng2025,dhungel2026},  to the best of our knowledge, a general description of the phase behavior around LACs, and of the metrological advantage it can provide, is still lacking.

Here, we show that the lock-in phase is indeed a valuable metrological observable. We find that phase-based measurements achieve the same shot-noise-limited sensitivity as amplitude-based ones, while benefiting from being ratiometric. Since the phase is obtained from the ratio of the two quadrature components, it naturally rejects multiplicative common-mode noise. This includes drifts in collection efficiency, caused by sample displacement or changes in fiber coupling, and variations in the number of optically active defects, for example due to charge-state conversion.

To understand how the phase encodes the field, we develop an analytical description of its evolution across the PL feature, starting from the simplest case of instantaneous relaxation, for which the phase jumps abruptly by $\pi$. We then include the finite relaxation time and show that this jump becomes an arctangent of finite width, which we derive as the sum of two contributions: a modulation dependent term, which requires an asymmetric dip, and one arising from the coexistence of several relaxation channels. We test the agreement of these predictions with simulations of the NV center at the ESLAC, and finally discuss the sensitivity of phase-based sensing.

\begin{figure}[h]
    \centering
    \includegraphics[width=0.9\linewidth]{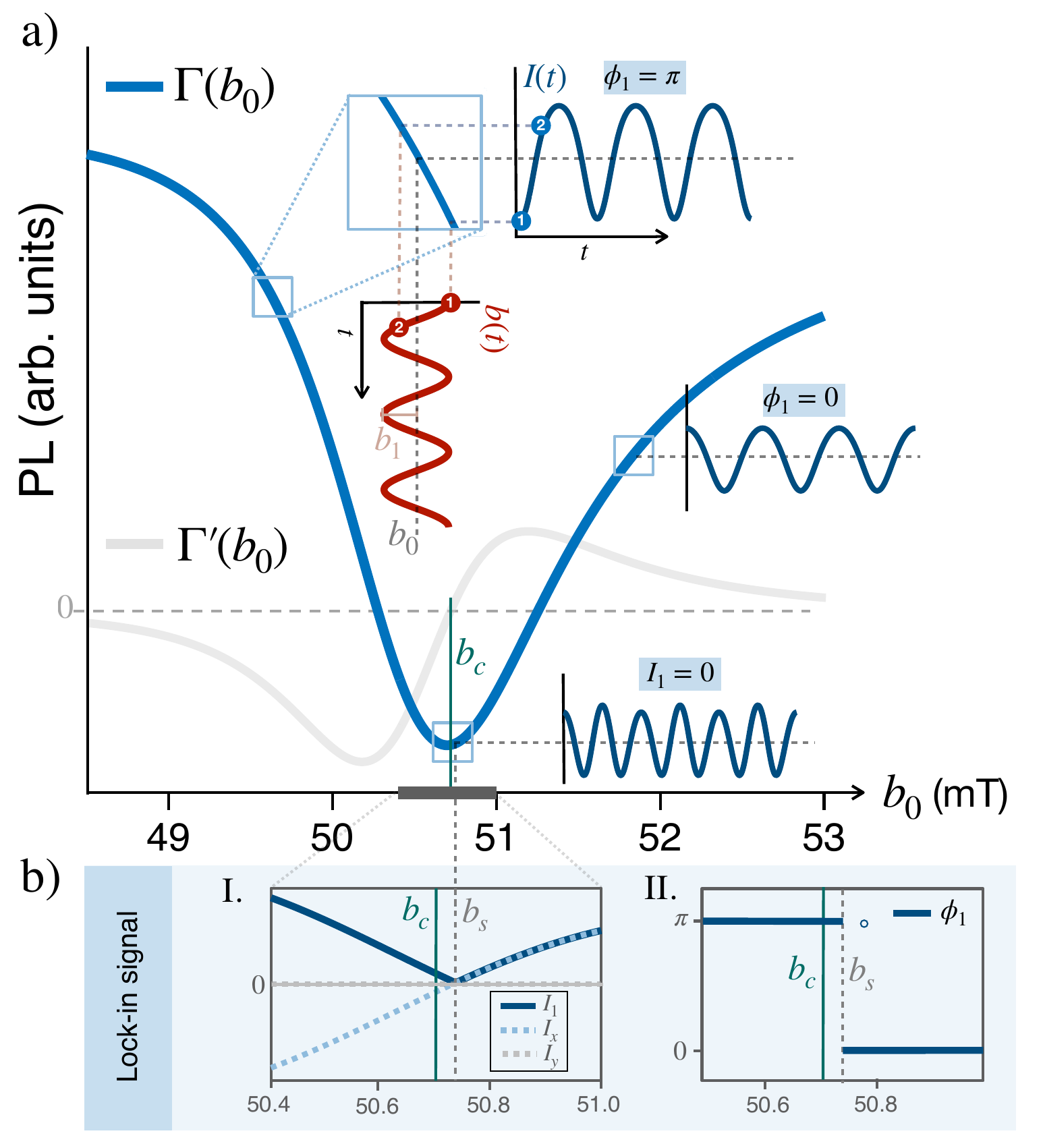}
    \caption{Schematic of the lock-in response to a modulated field at an asymmetric PL dip.
(a) Steady-state PL, $\Gamma(b_0)$ (blue), and its derivative, $\Gamma'(b_0)$ (gray, in arbitrary units), as a function of the working point $b_0$. 
The dashed gray line marks $\Gamma'=0$, which coincides with the minimum of the dip at $b_c$. The field is modulated as $b(t)=b_0+b_1\cos\omega t$ (red), and the PL follows it as $I(t)=\Gamma[b(t)]$ (dark blue traces). The insets show $I(t)$ for three working points. In the left wing, $\Gamma'<0$, so the response is in antiphase with $b(t)$ ($\phi_1=\pi$; numbered points are a guide to the eye). In the right wing, $\Gamma'>0$, and the response is in phase ($\phi_1=0$). Close to the minimum, $\Gamma'$ changes sign within each sweep, so the PL oscillates at twice the modulation frequency, and the first harmonic vanishes ($I_1=0$).
(b) Lock-in parameters. (I) Quadratures $I_X$, $I_Y$ and amplitude $I_1$ near the minimum (region marked by the gray bar in (a)). For instantaneous relaxation $I_Y=0$ and $I_1=|I_X|$, and $I_X$ changes sign at $b_s$, which is displaced from $b_c$ by the asymmetry of the dip. (II) Phase $\phi_1$ of the first harmonic, which changes abruptly by $\pi$ at $b_s$.}
    \label{fig:1}
\end{figure}

\textit{Model.--}
Consider a color center whose steady-state emission rate under continuous-wave laser pumping, $\Gamma(b)$, depends on the applied magnetic field $b$ through an asymmetric Lorentzian profile (Fig.~\ref{fig:1}a) as
\begin{equation}
\Gamma(b)= A_0 +A \frac{(\gamma(b)/2)^2}{(\gamma(b)/2)^2+(b_c-b)^2}.
\label{eq:lorentzian1}
\end{equation}
This is centered at $b_c$, with baseline $A_0$, amplitude $A$ and full width at half maximum $\gamma$. The latter is taken to grow linearly with the field, $\gamma(b)=\gamma_0+\epsilon (b-b_c)/b_c$, so that $\epsilon$ quantifies the asymmetry.  This general asymmetric Lorentzian profile can describe the PL dips found in LACs of several color centers, including the NV center in diamond \cite{Wickenbrock2016} and the silicon vacancy in SiC \cite{Tarasenko2018}. Recall that in these scenarios the mechanism behind the PL dip is spin mixing. In a simplified scheme where we only consider the two near degenerate spin levels, we can explain the spin mixing using the Hamiltonian
\begin{equation}
   H/\hbar=\Delta(b) s_z  + \Omega(b) s_x,
   \label{eq:hamiltonian}
\end{equation}
where $s_z$ and $s_x$ are the $\frac{1}{2}$-spin operators of this two-level subspace, $\Delta(b)=\gamma\cos\alpha\,(b-b_c)$ is the energetic gap between the levels, with $\gamma$ the gyromagnetic ratio and $\alpha$ the tilt of the field with respect to the axis of quantization of these spin levels, and $\Omega(b)=\gamma\,b\sin\alpha/\sqrt{2}$ is the coupling between them. The coherent spin population transfer is induced by the transverse field component present in $\Omega(b)$. Since this grows with the applied field, the mixing is stronger on the high-field side of the dip than on the low-field side, which broadens the former and makes the asymmetry a generic feature.

 For the lock-in detection, consider a modulated field $b(t)=b_0+b_1\cos(\omega t)$, where $b_0$ is the working point, while $b_1$ and $\omega$ are the modulation amplitude (of the order of $1$ mT) and frequency (of the order of $10$ kHz), respectively. Under this field, we expect the system to respond periodically, leading to a PL signal $I(t)$ that can be expanded in harmonics of the modulation,
 \begin{equation}
I(t)= I_0+I_1\cos(\omega t+\phi_1)+\text{(higher harmonics)},
\label{eq:instant}
\end{equation}
where $I_0$ is the DC component, and can be approximated as $I_0\simeq\Gamma(b_0)$ as long as the oscillation amplitude is small, $b_1\ll\gamma_0$. On the other hand, $I_1$ is the amplitude of the first harmonic and $\phi_1$ its phase. These parameters can be extracted via lock-in detection by demodulating the signal with two reference quadratures, $I_X$ and $I_Y$ as
\begin{align}
I_X&=\frac{2}{T}\int_0^{T} I(t)\cos(\omega t)\,dt=I_1\cos\phi_1,\\
I_Y&=-\frac{2}{T}\int_0^{T} I(t)\sin(\omega t)\,dt=I_1\sin\phi_1,
\label{eq:lockin}
\end{align}
with $T=2\pi/\omega$. The amplitude and phase then follow as
\begin{equation}
I_1=\sqrt{I_X^2+I_Y^2},\qquad
\phi_1=\arctan\!\left(\frac{I_Y}{I_X}\right),
\label{eq:amp_phase}
\end{equation}
where the branch of the arctangent is directly set by the signs of $I_X$ and $I_Y$.

 If the relaxation time of the spin system to the steady state is negligible compared to the rate of change of the modulation, the system is in its steady state at every instant and the emission tracks the steady state PL profile, $I(t)=\Gamma[b(t)]$. While this approximation may seem reasonable, we will see below that a finite relaxation time breaks it.  In this limit of instantaneous relaxation, these quadratures simplify [SM]. In particular, the in-phase quadrature $I_X$ can be rewritten as
\begin{equation}
I_X=b_1\,\mathbb{E}\!\left[\Gamma'\right],
\label{eq:Ix}
\end{equation}
where the prime denotes the derivative with respect to $b$ and $\mathbb{E}[f]=\frac{2}{T}\int_0^{T} f\,[b_0+b_1\cos\omega t]\,\sin^2\omega t\,dt$ is a weighted average of $f$ over the modulation sweep, normalized so that $\mathbb{E}[1]=1$. The out-of-phase quadrature, in contrast, vanishes $I_Y=0$. The latter implies that the amplitude $I_1=|I_X|$ and, importantly, that the PL phase $\phi_1$ can only take two values, $0$ and $\pi$, depending on the sign of $I_X$.

To interpret $I_X$ in Eq.~\eqref{eq:Ix}, it is useful to first consider a
working point away from the minimum, $|b_0|\sim\gamma_0$. There, $\Gamma'$ is
approximately constant over the modulation provided that $b_1\ll\gamma_0$, so
the average reduces to the local slope, $\mathbb{E}[\Gamma']\simeq\Gamma'(b_0)$,
and the slope sets the amplitude of the PL oscillation,
$I_1\simeq b_1|\Gamma'(b_0)|$. This result also holds
closer to the minimum, where $\Gamma'$ varies approximately linearly with respect to $b_0$ and its
variations average out over the symmetric modulation. This is the basis of
amplitude-based lock-in detection, which exploits this linear region, $\Gamma'(b_0)\simeq\Gamma''(b_c)\,b_0$, to convert the oscillation amplitude directly into the distance from the minimum. In Fig.~\ref{fig:1}.a the mapping from field modulation to PL signal at different working points is illustrated, where signals with different amplitudes are depicted. Apart from that, this figure also shows that, in turn, the sign of the slope sets the phase. In the right wing of the spectral dip, $\Gamma'(b_0)>0$ and $\phi_1=0$: the optical response is in phase with the modulation $b(t)$. In the left wing, $\Gamma'(b_0)<0$ and $\phi_1=\pi$: the response is in antiphase. The phase therefore changes by $\pi$ between the wings, and how in particular it evolves between them as the working point crosses the dip is exactly the subject of this work.

\begin{figure*}[!ht]
    \centering
    \includegraphics[width=\textwidth]{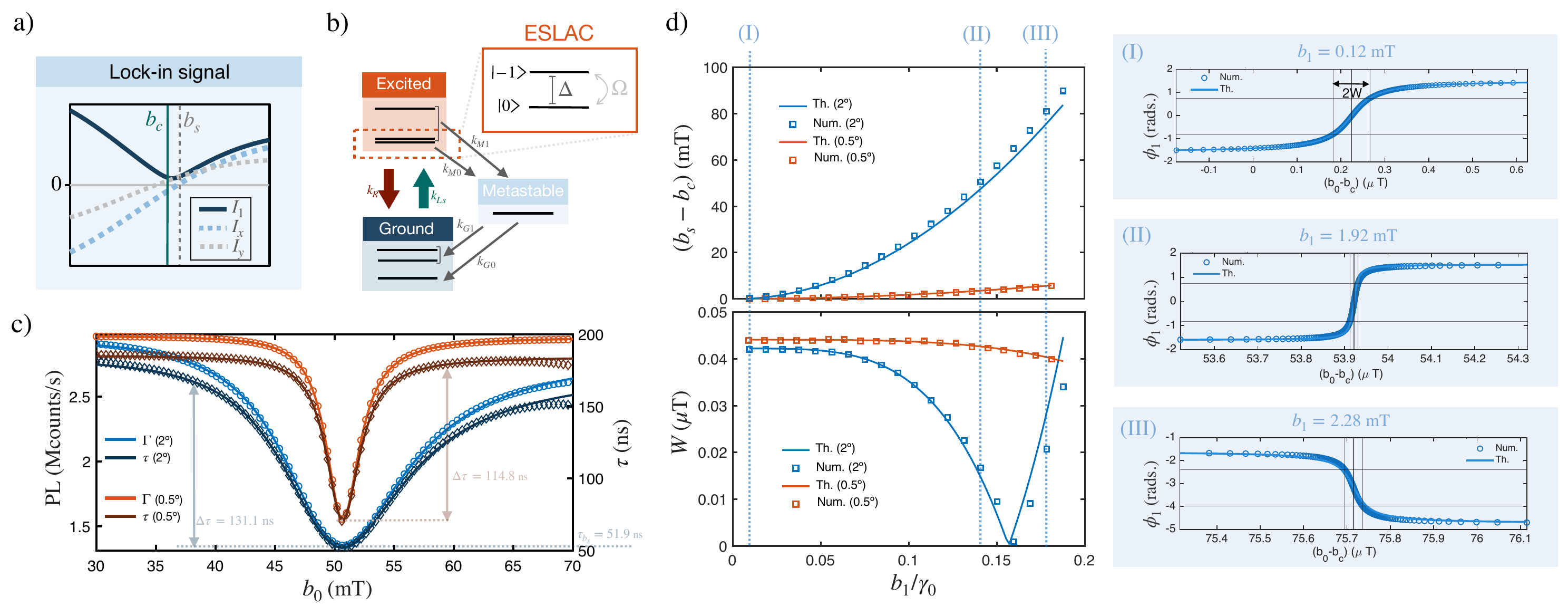}
    \caption{Phase transition of the lock-in signal for a system with finite relaxation time.
a) Sketch of the lock-in outputs around the PL dip analogous to that on Fig.\ref{fig:1}.b.I. $I_X$ vanishes at $b_s$, displaced from the minimum of the dip, $b_c$, while $I_1$ never reaches zero. b) Level scheme of the electronic NV spin states, visualising the optical pumping and decay rates used in simulations. Inset: excited-state level anticrossing (ESLAC) between $|{-1}\rangle$ and $|0\rangle$, with energy gap $\Delta$ and coupling $\Omega$, corresponding to the description in Eq.~(\ref{eq:hamiltonian}). c) Simulated steady-state PL, $\Gamma$ (left axis), and effective relaxation time, $\tau$ (right axis), as a function of $b_0$ for two field misalignment angles, $2^\circ$ and $0.5^\circ$. In all cases, markers show the numerical solution while continuous lines are Lorentzian fits. $\Gamma$ was fitted first for each angle, and its parameters were then held fixed to fit $\tau$, leaving only $\tau_0$ and $\Delta\tau$ free. The fit parameters are $b_c=50.71$~mT, $\gamma_0=12.81$~mT, $\epsilon=13.47$~mT, $A=-1.59$~Mcounts/s and $A_0=2.94$~Mcounts/s for $2^\circ$, and  $b_c=50.68$~mT, $\gamma_0=3.42$~mT, $\epsilon=3.50$~mT, $A=-1.41$~Mcounts/s and $A_0=2.96$~Mcounts/s for $0.5^\circ$. The fitted relaxation-time parameters are $\tau_0=183.1$~ns and $\Delta\tau=131.1$~ns ($2^\circ$), and $\tau_0=185.5$~ns and $\Delta\tau=114.8$~ns ($0.5^\circ$); the dotted line marks $\tau(b_s)=51.9$~ns for $2^\circ$. d) Shift $b_s-b_c$ (top) and half-width $W$ (bottom) of the $\pi$ transition as a function of $b_1/\gamma_0$. Markers show the numerical simulations and solid lines the analytical predictions, Eqs.~\eqref{eq:shift} and~\eqref{eq:Wtot}. Right: example $\phi_1$ curves for $2^\circ$ at the modulation amplitudes marked (I)--(III) in (d), $b_1=0.12$, $1.92$ and $2.28$~mT. Circles show the numerical result and the line shows the theoretical arctan (Th.), shifted along the $x$ axis to match the numerics. In these three panels, the vertical gray lines delimit the transition width $2W$, and their midpoint line corresponds to $b_s-b_c$. The horizontal gray lines mark $\phi_1$ values of $\pm\pi/4$ around the midpoint of the transition (the point of maximum slope), which define the half-width $W$.}
    \label{fig:2}
\end{figure*}

For an instantaneous relaxation, given that $\phi_1$ cannot achieve intermediate values, the transition is abrupt. It occurs at the working point $b_s$, where $I_X$ crosses zero and thus the first harmonic has no amplitude, leaving $\phi_1$ undefined, see Fig.~\ref{fig:1}.b.II. As described in Eq.~(\ref{eq:Ix}), $I_X$ goes to zero when the sweep-averaged slope vanishes. For an asymmetric spectral dip, given that the magnitude of the slope differs at both sides of the minimum $b_c$, the zero of the averaged slope is displaced from it. In particular, for a dip described by the Lorentzian in Eq.~\eqref{eq:lorentzian1},
\begin{equation}
b_s-b_c\simeq\frac{3}{4}\,\frac{\epsilon}{\gamma_0}\,\frac{b_1^2}{b_c}.
\label{eq:shift}
\end{equation}
That is, the larger the modulation amplitude $b_1$, the more of the asymmetric profile the sweep samples, and the further from $b_c$ the averaged slope vanishes. The same happens for a dip with stronger asymmetry (larger $\epsilon/\gamma_0$).

In real solid-state systems such as color centers, however, when the magnetic field changes the system needs a finite time $\tau$ to relax to the new steady state, so the PL 
lags the modulated field. If the relaxation time is short compared with the rate of change of the modulation function, $\omega \tau\ll 1$, the first order correction is given by the adiabatic approximation, 
\begin{equation}
I(t)\simeq\Gamma[b(t)]- \tau\,\frac{db}{dt}\,\Gamma'.
\label{eq:adiabatic}
\end{equation}
Note that as this correction is odd in time ($\frac{db}{dt}\propto \sin(\omega t)$), it only affects the out-of-phase quadrature, adding to it a nonzero value,
\begin{equation}
    I_y=-\omega b_1 \mathbb{E}[\tau \Gamma'],
\end{equation}
leading to
\begin{equation}
    \tan{\phi_1}= \frac{I_y}{I_x}=  \frac{-\omega \mathbb{E}[\tau \Gamma']}{ \mathbb{E}[\Gamma']}.
    \label{eq:phase}
\end{equation}
If the numerator is proportional to the denominator, as happens when the system relaxes to the steady state through a single channel with a decay time $\tau$ independent of the field, leading to $I_y= -\omega \tau \mathbb{E}$, both quadratures vanish at the same working point. The phase then only acquires a constant lag, $\arctan(\omega\tau)$, with respect to the modulation, and the sharp $\pi$ step is preserved. A finite width therefore requires $I_X$ and $I_Y$ to vanish at different working points. The first harmonic then never reaches zero amplitude, and the step relaxes into a transition of finite width, centered at the working point where $I_X$ vanishes, $b_s$. See Fig \ref{fig:2}.a.

Around $b_s$, the denominator of Eq.~\eqref{eq:phase} can be expanded to $\mathbb{E}[\Gamma']\simeq\Gamma''(b_s)\,(b_0-b_s)$, so Eq.~\eqref{eq:phase} takes the form 
\begin{equation}
    \tan\phi_1\simeq-\omega\tau_{b_s}-W/(b_0-b_s),
    \label{eq:phase_function}
\end{equation}
i.e.\ an arctan of half-width $W$. We find that there are two competing mechanisms in this width:
\begin{equation}
W=W_1\,(b_1)^4 - W_0.
\label{eq:Wtot}
\end{equation}

\emph{(i) A modulation-induced width $W_1b_1^4$.} Since both the PL dip and the reduction of $\tau$ arise from the spin mixing
around $b_c$, to leading order in the dip contrast both are expected to follow the
same profile, that is,
$\tau(b)\simeq\tau_0-\Delta\tau\,[\Gamma_0-\Gamma(b)]/A$.
In this case, Eq.~(\ref{eq:phase}) expanded around $b_s$ has a leading term of order 
$b_1^4$, and amplitude
\begin{equation}
W_1=\frac{\omega\,\Delta\tau\,\epsilon}{4\,b_c\,\gamma_0^{3}},
\label{eq:W1}
\end{equation}
which vanishes for a symmetric dip ($\epsilon=0$).

\emph{(ii) Multichannel relaxation width $W_0$.} Generally, in a solid-state color center several relaxation channels exist, each with a decay time $\tau_k$. The term $\tau\Gamma'$ in Eq.~\eqref{eq:phase} then decomposes as $\sum_k g_k\tau_k$, where $g_k$ is the contribution of channel $k$ to the change of the signal when the field shifts by $\delta b$. That is, $\Gamma'=\sum_k g_k$ [SM], which is in the denominator. In this picture, the effective decay time $\tau$ is recovered as $\tau=\sum_k \tau_k g_k/\sum_k g_k$. To extract the width, we focus at $b_s$, where the contributions $g_k$ cancel ($\sum_k g_k=\Gamma'\simeq0$). Conversely, because the relaxation times differ, the sum $\sum_k g_k\tau_k$ does not vanish. This leaves a residual out-of-phase signal, and hence a width term
\begin{equation}
W_0=\frac{\omega}{|\Gamma''|}\Big|\sum_k g_k\tau_k\Big|_{b_s},
\label{eq:W0}
\end{equation}
which is independent of $b_1$ and is set by the differences between the relaxation times. For example, in the simplest case where the channels can be grouped into a fast
($g_f$, $\tau_f$) and a slow ($g_s$, $\tau_s$) one, at $b_s$, $g_f=-g_s$  and
$W_0\propto|g_s|\,(\tau_s-\tau_f)$. Recall that both terms, $(i)$ and $(ii)$, vanish in the adiabatic limit $\omega\tau\to0$, where the abrupt step is recovered. 

\textit{Simulations and results.--} To validate the analytical calculations, we simulate a seven-level model of the NV center at the excited-state level anticrossing (ESLAC), see Fig.~\ref{fig:2}.b. The used relaxation rates are $k_L=k_R=(12~\mathrm{ns})^{-1}$ for pumping and radiative decay, $k_{M1}=(20~\mathrm{ns})^{-1}$ and $k_{M0}=(260~\mathrm{ns})^{-1}$ for the transitions to the metastable state from the $m_s=\pm1$ and $m_s=0$ levels, and $k_{G1}=(800~\mathrm{ns})^{-1}$ and $k_{G0}=(200~\mathrm{ns})^{-1}$ for the return to the ground state. We consider two different setups, each with a different tilting of the magnetic field with respect to the NV symmetry axis, $\alpha=0.5^\circ$ and $\alpha=2^\circ$. The tilt angle sets the strength of the spin mixing (see Eq.\ref{eq:hamiltonian}), and thus determines the shape of the dip. In both cases, the steady-state PL is well described by the asymmetric Lorentzian of Eq.~\eqref{eq:lorentzian1}, see Fig.~\ref{fig:2}.c, with fit parameters specified in the caption.

By analyzing the Liouvillian of the model [SM], we find that several relaxation channels are relevant. From their contributions $g_k$ and decay times $\tau_k$
we extract the effective relaxation time $\tau(b)$, which follows the same dip shape as the PL, see Fig.~\ref{fig:2}.c, supporting the assumption made in $(i)$. The fits yield $\Delta\tau=114.8$~ns for $\alpha=0.5^\circ$ and $\Delta\tau=131.1$~ns for $\alpha=2^\circ$, which determine $W_1$ through Eq.~\eqref{eq:W1}. We also extract $\tau_{b_s}=51.9$~ns for $\alpha=2^\circ$, which is needed to evaluate the full phase response of Eq.~\eqref{eq:phase_function}, plotted in Fig.~\ref{fig:2}.c. Interestingly, the decay modes can be grouped into a slow and a fast channel [SM] for both systems. Thus, $W_0$ can be straight away computed with the difference of these times, which are $(\tau_s-\tau_f)= 37.7$~ns for $\alpha=0.5^\circ$ and $48.0$~ns for $\alpha=2^\circ$.

We simulate lock-in detection for these two scenarios, with a modulation frequency $\omega/2\pi=100$~kHz and modulation amplitudes in the range $b_1/\gamma_0=0.01$--$0.2$, which corresponds to the regime where the approximations above are valid. We assume that the modulation field $b_1$ is applied along the same tilted direction as the static field, which is the simplest experimental configuration. As predicted, the phase shows a smooth $\pi$ transition in the vicinity of the dip minimum $b_c$. The displacement of its center, $b_s-b_c$, and the width of the transition are shown in Fig.~\ref{fig:2}.d, together with the theoretical estimation computed via Eq.\eqref{eq:shift} and \eqref{eq:Wtot}. There we plot $|W|$, since the sign of $W$ only determines the direction of the $\pi$ jump. The theoretical predictions are in good agreement with the numerical results, with small deviations at the largest $b_1/\gamma_0$, which we attribute to the breakdown of the approximation $b_1\ll\gamma_0$.

In addition, to showcase the continuous phase transition, we plot in Fig.~\ref{fig:2}.d numerically extracted $\phi_1$ with respect to the working point $b_0$ for $\alpha=2^\circ$
and three modulation amplitudes, $b_1= 0.12$, $1.92$ and $2.28$~mT. Given the two competing effects contributing to the width, (i) and (ii), cancel each other at $b_1=2$~mT, the curve at $b_1=2.28$~mT exhibits opposite direction of the $\pi$ jump with respect to the other two. Besides, they all have different widths (the arctans are ploted in scale) and their center $b_s$ drifts further away from $b_c$ with increasing $b_1$. The theoretical curves from Eq.~\eqref{eq:phase_function} are also shown, shifted horizontally so that their centers match the numerical ones, to facilitate the comparison of their shapes. Here, we observe that $\omega \tau_{bs}$ from Eq.~\eqref{eq:phase_function} and the width are correctly predicted.

\begin{figure}
    \centering
    \includegraphics[width=0.8\linewidth]{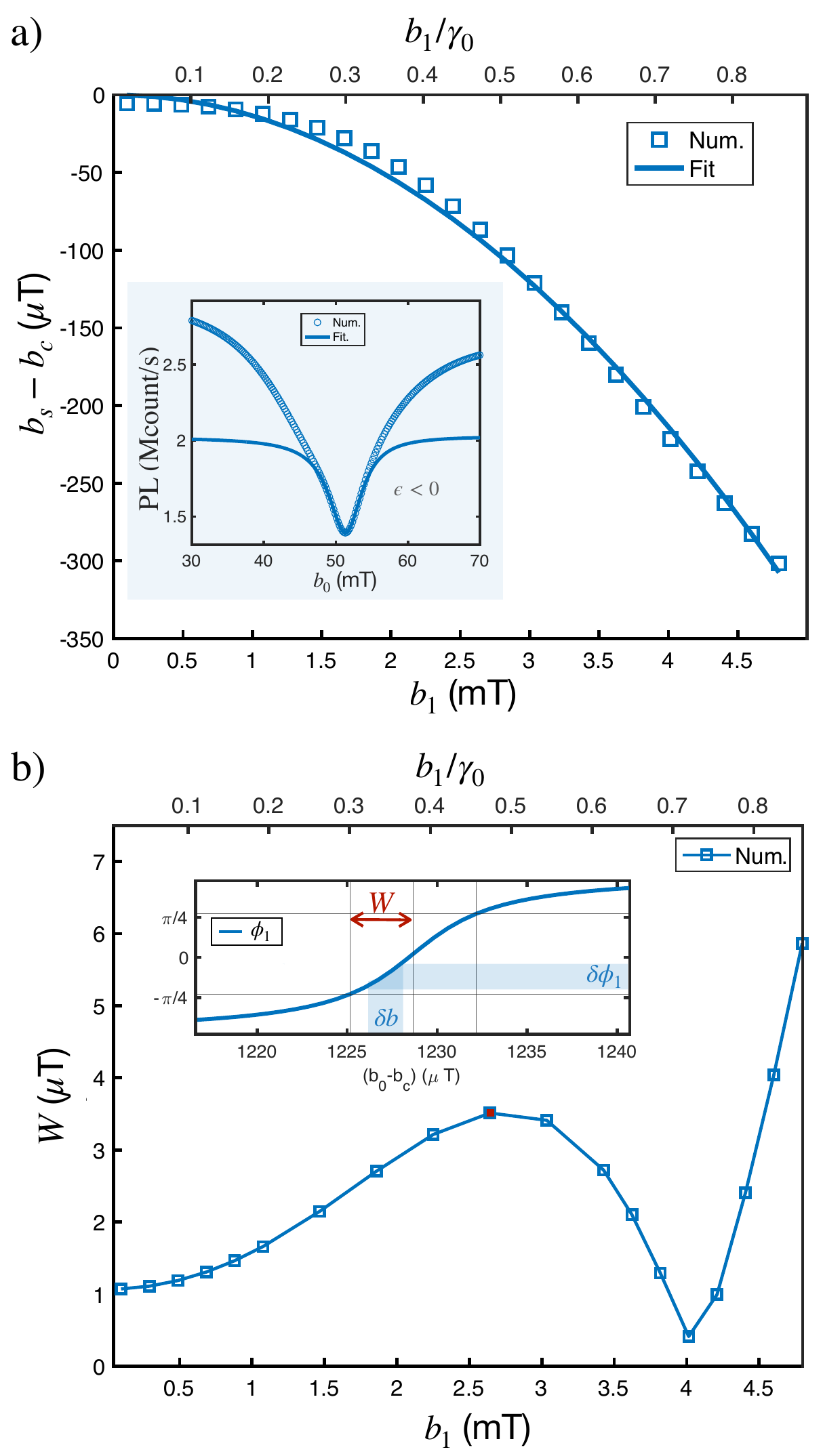}
    \caption{Lock-in phase detection at the ESLAC of an NV center with a $^{14}$N nuclear spin.
a) Displacement of the center of the $\pi$ transition, $b_s-b_c$, as a function of $b_1$ (bottom axis) and $b_1/\gamma_0$ (top axis). Markers: numerical simulation; line: fit to the quadratic dependence of Eq.~\eqref{eq:shift}. The shift is negative because the dip is asymmetric with $\epsilon<0$, as shown in the inset (PL as a function of $b_0$; circles: numerical, line: Lorentzian fit with parameters $[b_c$, $\gamma_0$, $\epsilon$, $A$, $A_0]$=[51.31$~\mathrm{mT}$, 5.58$~\mathrm{mT}$, \ \ -4.10$~\mathrm{mT}$, -0.63~$\mathrm{Mcount/s}$, 2.03 $\mathrm{Mcount/s}]$), optimized in the region $b_0=[49, 53]~\mathrm{mT}$. b) Half-width $W$ of the $\pi$ transition as a function of $b_1$ (markers: numerical, line: guide to the eye). Inset: $\phi_1$ as a function of $b_0-b_c$ for the working point marked in red corresponding to $b_1=2.64$~mT.  The vertical gray line in the middle corresponds to $b_s-b_c$, and the two adjacent lines delimit the transition width $W$, which corresponds to the value marked in red in the width graph. The horizontal gray lines mark $\phi_1$ values of $\pm\pi/4$ around the midpoint of the transition. Besides, the working principle of the magnetometer is depicted: a shift $\delta b$ on the working point $b_0$ changes the phase by $\delta\phi_1$.}
    \label{fig:3}
\end{figure}

To extend the analysis, we include the $^{14}$N nuclear spin (a spin-1 nucleus) in the seven-level model, enlarging the dimension of the simulated Hilbert space from 7 to 21. The $^{14}$N nuclear spin is particularly relevant around the ESLAC, because at these field values the continuously optically pumped electron spin of the NV polarizes the nucleus through hyperfine flip-flops. In turn, the nuclear state shifts the electronic levels and alters their mixing, modifying the shape of the PL dip, see inset in Fig.~\ref{fig:3}.a. In this case, the PL dip is not Lorentzian over its whole profile, but its central part is still well described by the asymmetric Lorentzian of Eq.~\eqref{eq:lorentzian1}, remarkably with a negative $\epsilon$, i.e.\ with the asymmetry reversed. We repeat the lock-in simulations for the same modulation frequency and tilt angle of $\alpha=2^\circ$, and we find that $b_s$ now decreases with increasing $b_1$, as expected from the sign of $\epsilon$, see Fig.~\ref{fig:3}.a. This shows that the direction of the asymmetry depends on the details of the system, while our analysis holds for either sign. Regarding the width of the arctan, shown in Fig.~\ref{fig:3}.b, it still exhibits an offset and a strong fourth-order term, but also contains contributions of other orders in $b_1$. We attribute these to higher-order corrections to the width arising from different relaxation channels, of which $W_0$ is only the leading, modulation-independent term.

Importantly, even this more complex system exhibits a continuous phase evolution across the dip minimum, where $\phi_1$ varies monotonically with $b_0$ over a finite width on the order of $\mu$T, tunable through $b_1$ and $\omega$. This makes the lock-in phase $\phi_1$ a potential metrological observable: with the working point set inside this region, a shift $\delta b$ on the working point $b_0$ changes the phase by $\delta\phi_1\simeq S_{\phi_1}\,\delta b$, so $\delta b$ is read directly from the measured phase through the calibrated curve $\phi_1(b_0)$. The performance of this readout is set by two quantities: the slope of the phase, $S_{\phi_1}=|\partial\phi_1/\partial b_0|$, whose mean value in the transition can be approximated as $S_{\phi_1}=\frac{\pi/2}{2W}=\frac{\pi}{4W}$, and the amplitude of the first harmonic. Interestingly, there is a trade-off between them, since a narrower transition is steeper but has a smaller
$I_1$ at its center.

To estimate the performance, consider the shot-noise-limited sensitivity,
\begin{equation}
\eta=\frac{1}{S_{\phi_1}C}\sqrt{\frac{2}{I_0}},
\label{eq:sens}
\end{equation}
where $C=I_1/I_0$ is the contrast of the first harmonic with respect to the DC
signal $I_0$. As an example, we take the $\phi_1$ curve plotted in
Fig.~\ref{fig:3}.b, obtained for a modulation amplitude $b_1=2.64$~mT, which
exhibits a width $|W|=3.51~\mu$T, then $S=0.22$~rad/$\mu$T, and a contrast $C=4.7\times 10^{-4}$ at $b_s$. For a
collection efficiency of 10\%, corresponding to $I_0\approx1.5$~Mcounts/s, this
gives $\eta\simeq11~\mu$T$/\sqrt{\mathrm{Hz}}$ per NV center, over a dynamic range of $2|W|\simeq7~\mu$T. Although this range is narrow, the bias field can be adjusted so that the total field, bias plus target, yields a working point $b_0$ that falls within the transition region.

In addition, note that the scheme retains the general benefits of all-optical magnetometry. This means that, apart from not requiring microwaves and the advantages that follow from this, it does not rely on the spin coherence of the NV center, so it is not limited by its coherence time. Instead, the NV center can be pumped and read out continuously, with close to unity duty cycle, and the field resolution improves with the integration time $t$ and the number of centers $N$ as $\delta b\simeq\eta/\sqrt{Nt}$.

Beyond these general benefits, measuring the field through the lock-in phase has a specific advantage over the standard approach based on the lock-in
amplitude. Both observables reach the same optimal shot-noise-limited sensitivity~[SM], but the amplitude is directly rescaled by drifts in the
collection efficiency, the detector gain or the lock-in gain, which bias the inferred field. Since these drifts affect $I_X$ and $I_Y$ by the same factor, they cancel in the phase, which depends on the ratio of the two quadratures, see Eq.~\eqref{eq:amp_phase}. The phase thus provides a field readout that is inherently robust to multiplicative noise.

\textit{Conclusions.--} In this work, we have shown that the finite-time response of an optical system leaves an intrinsic signature in its modulated PL. As a consequence, the phase of the first harmonic of the PL varies continuously with the magnetic field across a PL dip, instead of jumping abruptly by $\pi$ as expected for an instantaneous response. To explain this phenomenom, we derive an analytical description in which we anticipate the behavior of the phase and perform simulations of the NV center at the ESLAC, with and without the $^{14}$N nuclear spin, support it. Interestingly, this effect carries a metrological value that, to our knowledge, has so far gone unnoticed: it enables a robust, microwave-free readout of DC magnetic shifts, or of any quantity that enters through the zero-field splitting, such as strain, temperature or electric field.

Several avenues remain open. These include a detailed study of the sensing performance and its optimization over $b_1$ and $\omega$, operation in the opposite regime, where a near-abrupt $\pi$ jump would flag small field shifts, and an additional modulation for gradient detection. We expect this phase-based approach to extend naturally to other optically addressable spin systems, offering a simple and robust route to alternative AO solid-state quantum sensing.

\textit{Acknowledgements.--}  J. C. and O. W.  acknowledge the support of the European Union’s Horizon Europe research and innovation programme under Grant Agreement No. 101135742 (QUENCH). J. C. acknowledges support from the Agencia Estatal de Investigación through the project Modelizado, Optimización, y Esquemas de Magnetometría en Centros de Color (PID2024-161371NB-C21). J. C. and P. A. acknowledge the Basque Government Grant No. IT1887-26, and P. A. acknowledge support from the Basque Government through the NEMEA project (KK-2026/00112) and from Ikerbasque.

\onecolumngrid
\include{SI}

\end{document}